\documentclass[aps,reprint,superscriptaddress,prl]{revtex4-2}
\usepackage{soul}
\usepackage[normalem]{ulem}
\usepackage{graphicx}
\usepackage{bm}
\usepackage[per-mode=symbol]{siunitx}
\DeclareSIUnit{\bits}{bits}
\usepackage[T1]{fontenc}
\usepackage{mathptmx}
\usepackage{makecell}
\usepackage{csquotes}
\usepackage{threeparttable}
\usepackage{nicefrac}
\usepackage{xcolor}
\definecolor{hotblue}{RGB}{46,48,146}
\usepackage[colorlinks=true,allcolors=hotblue]{hyperref}
\usepackage{braket}
\usepackage{anyfontsize}
\usepackage{hhline}
\usepackage{makecell}
\usepackage[percent]{overpic}

\definecolor{blue}{RGB}{97,111,183}
\definecolor{orange}{RGB}{239,134,54}
\definecolor{green}{RGB}{0,133,125}
\definecolor{red}{RGB}{235,127,126}
\definecolor{yellow}{RGB}{235,235,100}

\definecolor{cw}{RGB}{31,139,1}
\definecolor{ccw}{RGB}{210,142,0}

\renewcommand{\hl}{}

\newcommand{\tcirc}[1]{\textcircled{\raisebox{-0.9pt}{#1}}}

\begin{document}
\newcommand{\FKP}{Institut für Festkörperphysik, Leibniz Universität Hannover, Appelstraße 2, 30167 Hannover, Germany}
\newcommand{\SCoPE}{Institut für Halbleiteroptik und Funktionelle Grenzflächen, Center for Integrated Quantum Science and Technology (IQ\textsuperscript{ST}) and SCoPE, University of Stuttgart, Allmandring 3, 70569 Stuttgart, Germany}
\newcommand{\LNQE}{Laboratorium für Nano- und Quantenengineering, Leibniz Universität Hannover, Schneiderberg 39, 30167 Hannover, Germany}
\newcommand{\PTB}{Physikalisch-Technische Bundesanstalt, Bundesallee 100, 38116 Braunschweig, Germany}
\newcommand{\IPMS}{Fraunhofer-Institut für Photonische Mikrosysteme, Maria-Reiche-Straße 2, 01109 Dresden, Germany}
\newcommand{\SKL}{Shanghai Key Laboratory of Superconductor Integrated Circuit Technology, Shanghai Institute of Microsystem and Information Technology, Chinese Academy of Sciences, Shanghai 200050, China}
\newcommand{\PTI}{Photon Technology Italy SRL, Via G. Gigante 174, 80128 Napoli, Italy}

\newcommand{\schemename}{\textit{STAMP} }
\newcommand{\schemenamefull}{\textit{STAMP} (Synchronization by Timing Analysis of Measured Photons) }

\title{Single Photons Carry the Clock:\\ Deterministic Quantum Synchronization over an Intercity Fiber Link}

\author{Joscha Hanel} \affiliation{\FKP} 
\author{Zenghui Jiang} \affiliation{\FKP}
\author{Jialiang Wang} \affiliation{\FKP}
\author{Eddy Patrick Rugeramigabo} \affiliation{\FKP}
\author{Fabian Klingmann} \affiliation{\IPMS}
\author{Ali Hreibi} \affiliation{\PTB}
\author{Jochen Kronjäger} \affiliation{\PTB}
\author{Tara Cubel Liebisch} \affiliation{\PTB}
\author{Raphael Joos} \affiliation{\SCoPE}
\author{Michael Jetter} \affiliation{\SCoPE}
\author{Daniela Salvoni} \affiliation{\PTI}
\author{Hao Li} \affiliation{\SKL}
\author{Lixing You} \affiliation{\SKL}
\author{Simone Luca Portalupi} \affiliation{\SCoPE}
\author{Jingzhong Yang} \email{jingzhong.yang@fkp.uni-hannover.de} \affiliation{\FKP}
\author{Peter Michler} \affiliation{\SCoPE}
\author{Stefan Kück} \affiliation{\PTB}
\author{Michael Zopf} \affiliation{\FKP} \affiliation{\LNQE}
\author{Fei Ding} \affiliation{\FKP} \affiliation{\LNQE}

\begin{abstract}
Synchronization between remote nodes is a fundamental requirement for quantum communication networks, demanding timing precision that exceeds those needed in classical networks. Conventional quantum network architectures commonly share timing between nodes using dedicated channels and hardware. Here we show that a sub-Poissonian quantum signal itself can be the timing reference: using photons from a deterministic quantum dot emitter, we introduce and implement the \schemenamefull scheme, which extracts clock information purely from the quantum signal. We test the scheme in a quantum communication setup and investigate its performance across various parameters. A timing precision of $22.0(5)\,\text{ps}$ is achieved under laboratory conditions, corresponding to a \hl{temporal two-photon overlap} of $99.80(1)\%$ for our source. We further demonstrate that comparable precisions are attainable when replacing stable clocks with low-cost crystal oscillators, and that the scheme maintains robustness over a field-deployed intercity fiber link with low signal-to-noise ratio. Scaling analysis and simulations predict that a precision of $30\,\unit{ps}$ is achievable across $5000\,\unit{km}$ of connected network using quantum light sources available today. These results prove the applicability of our scheme to coincidence-based quantum communication protocols leveraging deterministic quantum emitters, and highlight an avenue towards large-scale quantum networks based solely on quantum clock synchronization.
\end{abstract}

\maketitle

\section{Introduction} \label{sec:Introduction}
Photonic quantum networks are bound to enable a technological leap of historical proportion, and research on their implementation is accelerating around the globe due to their enormous potential \cite{kimbleQuantumInternet2008c, wehnerQuantumInternetVision2018a, gyongyosiAdvancesQuantumInternet2022}. They promise unconditionally secure communication, distributed quantum sensing \cite{lisdatClockNetworkGeodesy2016} and distributed quantum computing \cite{denchevDistributedQuantumComputing2008,nickersonFreelyScalableQuantum2014} -- all of which require, among other things, synchronization between remote network nodes. This can mean either agreement between two parties on the timing of individual photons in a send-receive scenario such as quantum key distribution (QKD) \cite{bennettQuantumCryptographyPublic2014c}, or \hl{precisely matching the} arrival times of photons from remote nodes \hl{to enable} two-photon Hong-Ou-Mandel interference \cite{hongMeasurementSubpicosecondTime1987b} \hl{as employed in photonic} quantum teleportation \cite{bennettTeleportingUnknownQuantum1993a,bouwmeesterExperimentalQuantumTeleportation1997b,strobelTelecomwavelengthQuantumTeleportation2025,laneveQuantumTeleportationDissimilar2025} or entanglement swapping \cite{bassobassetEntanglementSwappingPhotons2019b,zopfEntanglementSwappingSemiconductorGenerated2019d,beccaceciPhotonicEntanglementSwapping2026}. These procedures enable various architectures of distributed quantum computing \cite{divincenzoTopicsQuantumComputers1996,knillSchemeEfficientQuantum2001e,raussendorfOneWayQuantumComputer2001a} and quantum repeaters \cite{briegelQuantumRepeatersRole1998c,duanLongdistanceQuantumCommunication2001b,azumaAllphotonicQuantumRepeaters2015b}, both of which are essential building blocks of quantum networks.\\
Nonetheless, synchronization is often treated as a mature technical task rather than a fundamental challenge in quantum networks. In laboratory settings, dedicated electronic connections are typically employed \cite{liHighrateQuantumKey2023,vajnerSinglephotonAdvantageQuantum2026,wangTimebinEncodedQuantum2026,rubelingTransmissionMultilevelTimebin2026}, which are undesirable or infeasible for deployment. And although field deployments of quantum network building blocks have been demonstrated \cite{yangHighrateIntercityQuantum2024a,strobelHighFidelityDistribution2024,kuceraDemonstrationQuantumNetwork2024,beccaceciPhotonicEntanglementSwapping2026,bukiMetropolitanEntanglementDistribution2026}, their synchronization typically relies on GNSS-disciplined clocks, or requires dedicated hardware and service channels. Such approaches \hl{induce acquisition and maintenance cost}, reliance on third party infrastructure, and elevated spatial and power footprints for quantum nodes, hindering network scalability with increasing user numbers.\\
An alternative synchronization paradigm has emerged that extracts timing information directly from quantum signals. In photonic quantum networks, signals emitted by a remote source node inherently carry its \hl{timing} information, and exploiting this built-in reference enables synchronization without requiring dedicated hardware. However, techniques based on this principle have \hl{mostly} been limited to simple protocols employing weak coherent sources \cite{takenakaSatellitetogroundQuantumlimitedCommunication2017,calderaroFastSimpleQubitBased2020a,cochranQubitBasedClockSynchronization2021a,wangSynchronizationUsingQuantum2021,weiResourceefficientQuantumKey2023a,zahidySinglephotonbasedClockAnalysis2023,spiessClockSynchronizationPulsed2023,milletAnalyticalModelOfClockDrift2026} or nondeterministic entanglement sources \cite{valenciaDistantClockSynchronization2004,hoClockSynchronizationRemote2009,leeSymmetricalClockSynchronization2019,quanHighprecisionNonlocalTemporal2020,spiessClockSynchronizationCorrelated2023a}, and \hl{the exploration of} their potential for more sophisticated protocols requiring deterministic quantum light sources \hl{is only beginning} \cite{alqedraEntanglementverifiedTimeDistribution2026}.\\
Here we report on the \hl{implementation} of a quantum synchronization scheme using a deterministic quantum light source (QLS), and on \hl{the first} application \hl{of such a scheme} over an intercity fiber link. We motivate and develop the \schemenamefull scheme for synchronization, and characterize its performance with regard to applicability in versatile and complex quantum networks \cite{divincenzoTopicsQuantumComputers1996,kimbleQuantumInternet2008c,wehnerQuantumInternetVision2018a,vajnerQuantumCommunicationUsing2022b}.
As the central figure of merit for synchronization, the timing precision $\sigma_t$ is evaluated for various quantum network protocols in terms of their architectural requirements. The \schemename scheme is implemented with a telecom quantum-dot (QD) single photon source (SPS), achieving a synchronization performance of $\sigma_t=22.0(5)\,\text{ps}$ in the laboratory by systematically optimizing experimental parameters. To test the \hl{scheme's} robustness in the field, we deploy the scheme accross a $79\,\text{km}$ fiber link between Hannover and Braunschweig, Germany. With $\sim31\,\unit{dB}$ link loss, we obtain a timing precision of $\sigma_t=399.0(4)\,\text{ps}$ by extracting the timing information from transmitted single photons. Scalability \hl{simulations} based on state-of-the-art photon sources suggest that tens-of-picoseconds precisions are achievable over thousands of kilometers of chained fiber connections. These results demonstrate the feasibility of QLS-based synchronization schemes towards resource-efficient and scalable photonic quantum networks.
\section{Methods} \label{sec:Methods}
\subsection{Synchronization in Network Architectures}
In many quantum communication protocols, precise timing information of quantum signals is essential for active control, interference, and post-processing. The timing error $\delta t$, defined as the difference between expected and measured photon arrival times, is therefore a central quantity of interest, and must be minimized continuously to maintain faithful performance. The aforementioned scheme adjusts the expected arrival time iteratively to minimize $\delta t$. The standard deviation of $\delta t$ throughout a measurement, $\sigma_t$, thus reveals the timing \hl{precision} performance of the scheme. It can be translated directly into relevant metrics such as bit alignment and post-selection accuracy \cite{kupkoToolsPerformanceOptimization2020b,yangHighrateIntercityQuantum2024a} or success rates for photonic coincidences \cite{polletNearidenticalPhotonsDistant2026}. and is therefore adopted as the primary metric for evaluating the performance of synchronization in quantum networks. We note that timing offsets are determined only up to a constant multiple of the system repetition period $\tau$, which can be recovered by cross-correlation techniques \cite{calderaroFastSimpleQubitBased2020a,cochranQubitBasedClockSynchronization2021a,krauseClockOffsetRecovery2024} but has no influence on the reported precisions. In this context, the term \textit{synchronization} describes the regular adjustment of \hl{a local clock based on a signal emitted by a remote one, thus taking into account variations in transmission delay. This slightly differs from the notion of the term in the area of time and frequency dissemination, where it refers to the creation of an exact copy of a given oscillator at a remote location while compensating for transmission delay changes, usually by means of a feedback loop requiring bidirectional signal exchange} \cite{lipinskiWhiteRabbitPTP2011a,krehlikELSTABElectronicallyStabilized2015}.
\begin{figure}[ht]
    \centering
    \includegraphics{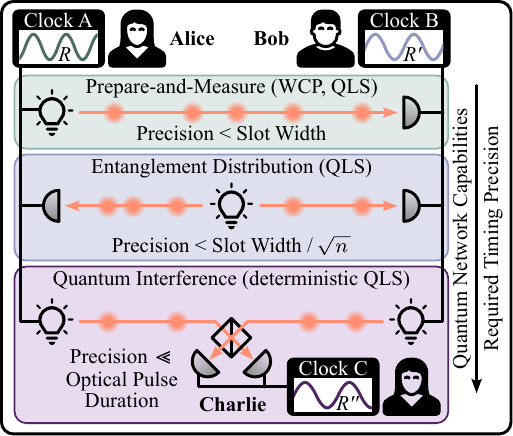}
    \caption{\textbf{Photonic quantum network protocols and corresponding synchronization constraints using weak coherent pulses (WCPs) and quantum light sources (QLS).} As communication protocols advance, their associated synchronization requirements on the timing precision $\sigma_t$ become more stringent.} 
    \label{fig:Architecture}
\end{figure}

Figure \ref{fig:Architecture}(a) illustrates three fundamental building blocks that any quantum network topology can be broken down into, and corresponding synchronization objectives: i) locking a receiver clock to that of a sender, ii) synchronizing two receiver clocks to each other via a common distributor, and iii) synchronizing two sender clocks to each other via a common detector. The repetition rates measured by senders and receivers will generally differ due to clock frequency offset (the mean difference between clock frequencies), drift (the offset change over time)\hl{, and phase noise (due to variable propagation delay)}. A synchronization scheme serves two purposes: first, recovering a repetition rate from the sparse photon arrival times, and second, adjusting photon arrival times to follow a consistent temporal distribution. The precision of this second step defines the timing precision $\sigma_t$. For faithful temporal filtering and post-selection of events, performing it in software is sufficient; for aligning arrival times e.g. for two-photon coincidence measurements, hardware adjustments are required. Overall, the scheme works by continuously tracking and \hl{minimizing} frequency and timing offsets between \hl{expected and measured detection times}.\\
For multi-party network protocols ($>2$ parties), synchronization performance can be evaluated by breaking down the network into individual point-to-point connections. In the circumstance of entanglement distribution, if Alice and Bob receive entangled photons from Charlie, they each synchronize to Charlie's clock rather than directly to each other. Assuming the timing errors $\delta_t^{\text{AC}}$ and $\delta_t^{\text{BC}}$ to be independent normal random variables, the timing precision scales with the number of connections as $\sqrt{n}$ -- here,  $\sigma_t^{\text{AB}}=\sqrt{(\sigma_t^\text{AC})^2+(\sigma_t^\text{BC})^2}$. The experiment in this work is conducted with $n=1$, while a factor $\sqrt{2}$ is included for calculating synchronization-dependent photonic temporal overlaps where $n=2$.

\subsection{Experimental Setup and Scheme} \label{subsec:Setup}
\begin{figure*}[t]
    \centering
    \includegraphics{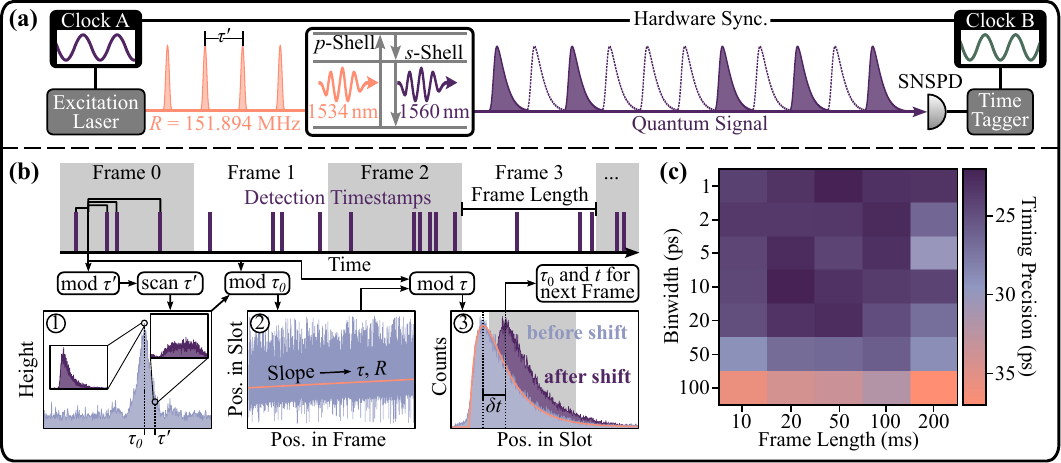}
    \caption{\textbf{Synchronization experiment with a semiconductor QD.} \textbf{(a)} Experimental configuration in a send-and-measure scenario. SNSPDs: superconducting nanowire single-photon detectors. Black lines indicate electronic connections; orange/purple traces denote excitation laser/emitted single photons, respectively. \textbf{(b)} Algorithmic steps of the \schemename scheme. \textbf{(c)} Timing precision as a function of frame length and histogram bin size.}
    \label{fig:Algorithm}
\end{figure*}
To evaluate the performance of the scheme, we employ the experimental setup displayed in Fig. \ref{fig:Algorithm}(a). An In(Ga)As/GaAs QD embedded in a circular Bragg grating device \cite{nawrathBrightSourcePurcellEnhanced2023a}, cooled to $3.7\,\si{K}$, is $p$-shell excited by a pulsed laser at a repetition rate of $R'=151.894\,\si{MHz}$ and governed by clock A. The emitted photons are spectrally filtered and directed either to characterization setups (see supplementary material \cite{supplementaryMaterialNoCitations}) or into the quantum channel. The QD emits single photons at $1560.26(1)\,\unit{nm}$ with $g^{(2)}(0)=0.84(1)\%$, corresponding to the second transition of a two-step decay process ($p$-shell $\to$ $s$-shell, $s$-shell $\to$ ground state). The fitted lifetimes of the $p-$ and $s-$shell states are $T_1^p=141(1)\,\unit{ps}$ and $T_1^s=842(1)\,\unit{ps}$, respectively \cite{supplementaryMaterialNoCitations}. After transmission through the quantum channel, the photons are detected by a superconducting nanowire single-photon detector (SNSPD, PhoTec), and detection timestamps are recorded by a time tagger (Swabian Instruments TimeTagger X) governed by clock B. Depending on the measurement objective, clocks A and B are operated either independent, or share a common hardware reference. Throughout the remainder of this article, we describe the experimental configuration and performance using the naming convention listed in table \ref{tab:parameters}. The communicating parties are labeled as Alice (remote) and Bob (local), and the terms frequency and repetition rate as well as oscillator and clock are used interchangeably.
\begin{table}[hbpt]
    \centering
    \begin{tabular}{c | l}
    Parameter & Description\\
    \hline
    $R'$, $\tau'$ & \hl{Transmitted} signal repetition rate and period as defined by Clock A\\
    $R$, $\tau$ & \makecell[l]{\hl{Received} signal repetition rate and period as extracted from\\ synchronization procedure governed by Clock B}\\
    $\tau_0$ & Estimate for $\tau$ obtained from histogram scan\\
    $t$ & Total timing offset between Alice and Bob\\
    $\delta R$, $\delta t$ & Values by which $R$ and $t$ are updated after one iteration\\
    $\sigma_{R}$, $\sigma_t$ & Standard deviations of $\delta R$ and $\delta t$
    \end{tabular}
    \caption{Experimental parameters and notation.}
    \label{tab:parameters}
\end{table}

Figure \ref{fig:Algorithm}(b) illustrates the steps of our synchronization scheme. Detected timestamps are grouped into frames of fixed time duration \hl{(as defined by clock B)}, and the synchronization procedure is performed iteratively for every frame in real time, meaning that each frame is analyzed while the next one is being recorded.\\
First (only in frame 0), an initial guess for the repetition rate is obtained. This procedure is illustrated in step \tcirc{1} of figure \ref{fig:Algorithm}(b): Given a nominal repetition period (typically $\tau'$ defined by Alice), a histogram is computed from all arrival times modulo $\tau'$ (right inset). The period is then scanned over some interval around $\tau'$, and the maximum height of each histogram is recorded (main plot). The initial guess $\tau_0$ is then extracted by simply finding the histogram with the greatest maximum height (left inset).\\
In step \tcirc{2}, events are sorted into time slots of size $\tau_0$, and the arrival time of events within their slots (labeled their \textit{slot time}) is examined over one time frame. If, throughout the frame, events tend to be detected increasingly late (early) in their slots, it is inferred that $\tau_0$ underestimates (overestimates) the true repetition period. A linear fit is employed to precisely quantify this error and compute the final guess as $\tau = \tau_0 / (1-a)$ (with $a$ the slope of the fit). And finally in step \tcirc{3}, all events in the frame are again sorted into a histogram depending on their slot time (based on the updated $\tau$), the temporal position of this histogram is extracted from a fit (see supplementary \cite{supplementaryMaterialNoCitations}), and all event timestamps \hl{in the frame} are corrected by a time $\delta t$ to shift the histogram to a pre-defined position.\\
To account for clock drift, the recovered repetition rate $R=1/\tau$ and total timing offset $t$ are tracked and updated continuously. The respective changes during each iteration are labeled $\delta R$ and $\delta t$. Step \tcirc{1} executes only once at the beginning of a measurement run; steps \tcirc{2} and \tcirc{3} execute repeatedly using the previous iteration's results as initial estimates. The system presented here performs all corrections at the software level, and the individual steps are similar to those reported previously by other groups \cite{calderaroFastSimpleQubitBased2020a,spiessClockSynchronizationPulsed2023}.

\section{Results and Discussion} \label{sec:Results}
\begin{figure*}[http]
    \centering
    \includegraphics[width=\textwidth]{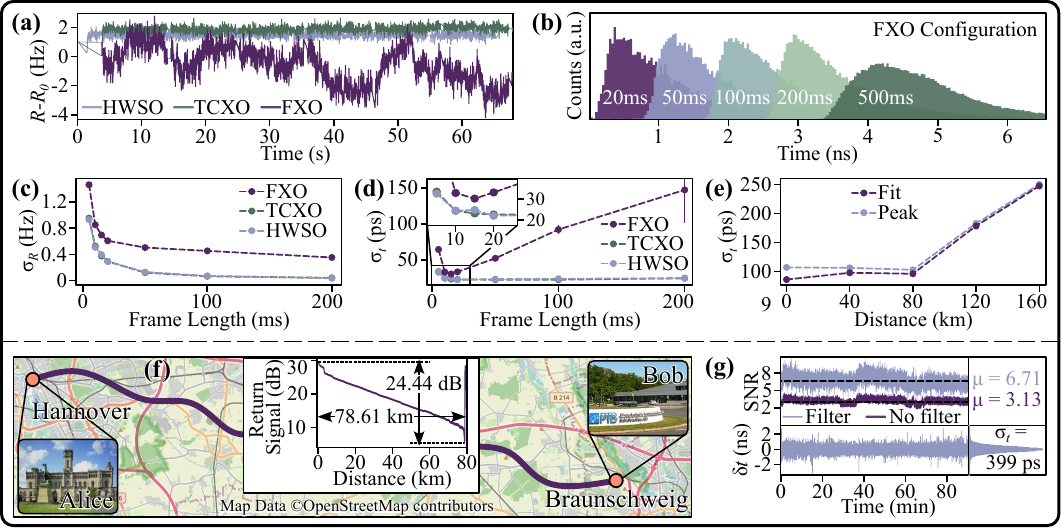}
    \caption{\textbf{System performance under varying experimental parameters.} \textbf{(a)} Frequency drift for different oscillator configurations, as recovered by the scheme. All data is vertically shifted to identical values at $t=0$ for comparability. \textbf{(b)} Occurrence of slot times throughout a time frame, for different frame lengths in the FXO configuration. Horizontal offsets added for clarity. \textbf{(c)} Frequency precision and \textbf{(d)} timing precision over frame length for different oscillator configurations. Inset: zoom on framed area. \textbf{(e)} Timing precision over distance, using different lengths of fiber spools. Frame length = $100\,\unit{ms}$, binsize = $100\,\unit{ps}$. \textbf{(f)} Schematic of the experimental configuration in the field test. Inset: Optical time-domain reflectometry (OTDR) measurement showing the transmission distance and loss of the 'Niedersachsen Quantum Link'. \textbf{(g)} Results of the 90-minute link measurement. Top: Signal-to-noise ratio (SNR) of the transmitted signal with and without temporal filtering. Bottom: Time-dependent timing error and corresponding timing precision.}
    \label{fig:Performance}
\end{figure*}
The performance of the scheme with regard to $\sigma_t$ \hl{-- the standard deviation in $\delta t$ over the respective measurement run --} is studied under increasingly challenging conditions by varying algorithmic parameters, oscillator type, and channel loss, assessing the scheme's  performance under a wide range of experimental configurations. Finally, the real-world applicability of the scheme is demonstrated over a field-deployed intercity fiber link, using the telecom C-band single-photon emission of the QD source.

\subsection{Systematic Performance Characterization}
As a baseline, we evaluate the dependence of the timing precision $\sigma_t$ on the data acquisition frame length and the bin width used for the recovered histogram. To isolate scheme performance from effects induced by clock drift and detection noise, the measurements are performed with a direct connection between Alice and Bob ($0\,\unit{km}$ fiber length), a high count rate of $2.6\,\unit{Mcts/s}$ (operating at the SNSPD saturation limit), and hardware-synchronized oscillators. Figure \ref{fig:Algorithm}(c) presents the dependence of $\sigma_t$ on both parameters. No clear dependence on frame length is observed, likely because the reduction in frequency errors from more accurate linear fits over longer frames is counteracted by increased error accumulation time. Narrower bins provide better event timing resolution allowing more accurate and reliable fits, but the precision plateaus for bin widths below $20\,\unit{ps}$ as limited event rates increase statistical uncertainty. The optimal timing precision is $\sigma_t=22.0(5)\,\unit{ps}$ (for $50\,\unit{ms}$ frame length and $1\,\unit{ps}$ bin width). This corresponds to a $99.80(1)\%$ temporal self-overlap for our source, translating directly into success probabilities for two-photon interference \cite{polletNearidenticalPhotonsDistant2026} applicable to various quantum network protocols \cite{yinExperimentalMeasurementdeviceindependentQuantum2017, robertsExperimentalMeasurementdeviceindependentQuantum2017,zopfEntanglementSwappingSemiconductorGenerated2019d,beccaceciAllphotonicEntanglementSwapping2025}.


We next examine the impact of clock drift, which invalidates any extracted frequency $R$, and consequently the inferred timing offset $t$, after a certain time. \hl{Three experimental configurations are compared}, where Alice and Bob use hardware-synchronized oscillators as above (HWSO configuration), the independent temperature-controlled oscillators of their respective devices (TCXO configuration), or independent free-running crystal oscillators without active control (FXO configuration) \cite{supplementaryMaterialNoCitations}. Figure \ref{fig:Performance}(a) displays absolute recovered frequencies (corrected for initial clock offset) in each configuration, illustrating typical clock drifts that need to be compensated. In the FXO configuration, frequency drifts of several $\unit{Hz}$ over a few seconds were common. Figure (b) shows that for frame lengths above $\sim200\,\unit{ms}$ in the FXO configuration, the recovered arrival time histograms start broadening as the linear fit function is no longer a valid model for clock drift at these timescales, leading to a dilution of the recoverable timing information. Figures \ref{fig:Performance} (c) and (d) reveal that introducing clock drift via the FXO configuration leads to a sweet spot in the frame length ($\sim10-20\,\unit{ms}$) where optimal timing precisions can be obtained. While frequency precision is suboptimal there, this is overcompensated by short error accumulation times and quick regular updates of frequency and timing offsets. The best timing precisions are $\sigma_t^{\text{HWSO}}=22.0(5)\,\unit{ps}$, $\sigma_t^{\text{TCXO}}=22.3(7)\,\unit{ps}$, and $\sigma_t^{\text{FXO}}=30.3(4)\,\unit{ps}$, obtained at frame lengths of $20$, $100$, and $15\,\unit{ms}$ respectively. All three correspond to temporal self-overlaps well above $99\%$, indicating that the scheme remains applicable even with low-cost timing hardware. Remarkably, the TCXO and HWSO configurations show nearly identical performance across the examined range of frame lengths.\\
To probe the applicability of the scheme in long-haul communication scenarios, its performance is evaluated for increasing transmission distances by employing fiber spools as the quantum channel. To improve robustness in noisy environments and computation speed, a simplified timing extraction method is introduced that uses the peak position of the respective histograms, instead of fitting them with a decay function. Figure \ref{fig:Performance}(e) shows the timing precision obtained for both methods in the FXO configuration at spool lengths varying from $0-160\,\unit{km}$ in $40\,\unit{km}$ steps. A frame length of $100\,\unit{ms}$ and bin width of $100\,\unit{ps}$ were used throughout, increasing robustness at low count rates while allowing direct comparison across distances.\\
The bin width limits the precision $\sigma_t$ for both methods to $\sim100\,\unit{ps}$ for distances below $80\,\unit{km}$. Then, $\sigma_t$ increases linearly (logarithmically with decreasing count rates) beyond this distance. The linear frequency fit yields nearly constant performance across the examined distances (see supplementary \cite{supplementaryMaterialNoCitations}), as it requires comparatively little data to produce an accurate slope estimate. The observed scaling of $\sigma_t$ is attributed to the increasing uncertainty in the individual $\delta t$ measurements caused by statistical noise in the respective histograms. At the longest distance, a timing precision of $251\,\unit{ps}$ is achieved with the peak method. As the methods yield nearly identical performance particularly at lower count rates, the peak method represents a computationally inexpensive option in low-signal environments.

\subsection{Field Test}
To underline this robustness and demonstrate the real-world applicability of the scheme, a 90-minute trial run over the 'Niedersachsen quantum link', a $79\,\unit{km}$ optical fiber connecting the Leibniz University in Hanover (LUH) to the Physikalisch-Technische Bundesanstalt (PTB) in Braunschweig, was performed. The trial utilized the FXO configuration, and employed the peak method for timing extraction. Schematics and characteristics of the link are shown in Fig. \ref{fig:Performance}(f). To replicate realistic experimental conditions, encoding and decoding setups for polarization-based BB84 QKD \cite{hanelUltrastableNearunityfidelityDynamic2026} were included at the two ends of the quantum channel, introducing additional loss and requiring temporal alignment of detection events across four decoder output channels. The event rate is reduced to $\sim3\,\si{kcts/s}$ on average, under a total loss of $\sim31\,\unit{dB}$ for the setups and link. To verify correct operation of the scheme without a reference clock to compare against, a $2\,\si{ns}$ temporal filtering window is applied to detected events. Signal-to-noise ratios (SNRs) are then computed based on count rates and a previously calibrated dark count rate of $760\,\text{cts/s}$ across all four channels with a blocked quantum signal. Figure \ref{fig:Performance}(g) shows that the filtering procedure enhances the SNR by a factor of $2.14$ on average.\\
The evolution of the timing error $\delta t$ throughout the measurement is displayed in Fig. \ref{fig:Performance}(g), along with its distribution histogram yielding a timing precision of $\sigma_t=399.0(4)\,\unit{ps}$. This value is approximately an order of magnitude below the threshold for successful bit alignment ($\delta t < \tau/2$), and corresponds to a temporal self-overlap of $65.86(7)\%$ for our source. Requiring both $\delta t < \tau/2$ and $\text{SNR}_{\text{filtered}} > \text{SNR}_{\text{raw}}$ as criteria for a valid recovery gives a success rate of $100\,\%$, with no failed recoveries in $27\,000$ iterations.\\
\begin{figure*}[http]
    \centering
    \begin{overpic}[width=\textwidth]{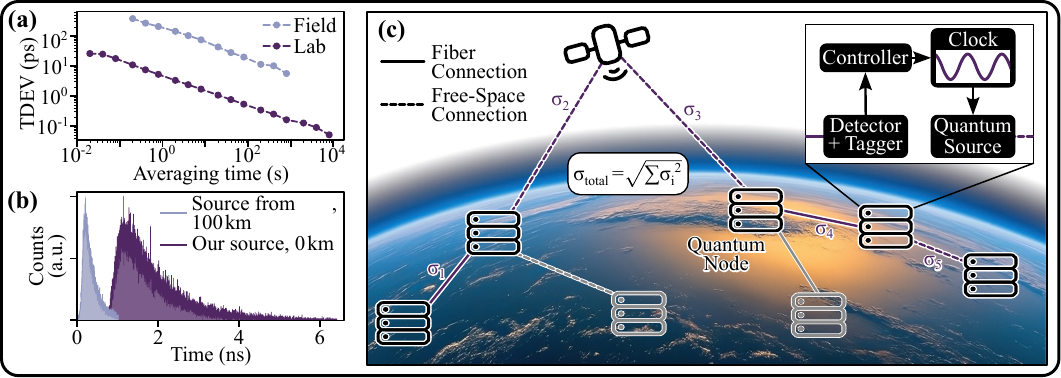}
        \put(28.2,15.75){\cite{zahalkaPhotonicSourceHalfaGHz2026}}
    \end{overpic}
    \caption{\textbf{Pathway to applicability of the \schemename scheme.} \textbf{(a)} Time deviations (TDEV) for the field-link measurement and a 12-hour lab measurement ($20\,\unit{ms}$ frame length, $10\,\unit{ps}$ bin width, FXO configuration, $0\,\unit{km}$), calculated from $\delta t$ values. \textbf{(b)} Simulated arrival time histograms for our source and a bright reference source \cite{zahalkaPhotonicSourceHalfaGHz2026}. For the latter, a frequency conversion efficiency of $47\%$ is included \cite{strobelTelecomwavelengthQuantumTeleportation2025}, along with a $100\,\unit{km}$ fiber transmission loss. A $20\,\unit{ms}$ frame length and a $1\,\unit{ps}$ bin width are used in the simulation. \textbf{(c)} Exemplary quantum network architecture with event-based synchronization across multiple links, spanning large distances and various channel types.}
    \label{fig:Application}
\end{figure*}
\subsection{Comparison and Emulation}
Finally, we assess the applicability of the scheme to future quantum networks in terms of achievable timing precisions under experimentally realistic conditions. Figure \ref{fig:Application}(a) displays the \hl{in-loop} time deviation (TDEV) for the link measurement and a 12-hour measurement in the laboratory. Across the entire measured range of averaging durations, the laboratory implementation achieves lower TDEV than the \hl{previously reported event-based implementations}\cite{spiessClockSynchronizationPulsed2023,wangSynchronizationUsingQuantum2021} \hl{and state-of-the-art GNSS synchronization schemes with atomic clocks} \cite{wangAnalysisGNSSCommon2025}, and offers a timing precision similar to the White Rabbit protocol \cite{gerritsWhiteRabbitassistedQuantum2022,mckenzieClockSynchronizationCharacterization2024,amies-kingUnrepeatedWhiteRabbit2025}. A TDEV of $5\times10^{-2}\,\unit{ps}$ is reached at $8\times10^3\,\unit{s}$ averaging time, which is made possible by the continuous self-stabilization of the scheme. \hl{While a direct comparison disregards the difference in synchronization objectives and measurement procedures (in-loop vs. out-of-loop TDEV), it still provides insight into the respective techniques' applicability in the aforementioned quantum network applications.}\\
Figure \ref{fig:Application} illustrates a potential pathway for future application of the scheme. A QLS with shorter lifetime and higher efficiency leads to higher signal rates, from which timing information can be recovered more accurately. Figure \ref{fig:Application}(b) shows a simulated arrival time histogram with a state-of-the-art QD single-photon source \cite{zahalkaPhotonicSourceHalfaGHz2026}. Using its reported performance, we explore the applicability of our scheme to scalable quantum networks through simulations \cite{supplementaryMaterialNoCitations}. Timing precisions of $\sigma_t\sim5\,\unit{ps}$ are obtained at a loss of $30\,\unit{dB}$, corresponding to $150\,\unit{km}$ transmission distance under the assumption of $0.2\,\unit{dB/km}$ fiber loss. Fig. \ref{fig:Application}(c) shows an exemplary network architecture comprising multiple quantum nodes, illustrating how the precision of the scheme scales with the number of chained connections, as well as its applicability to common channel types with minimal hardware at each individual node. The above-mentioned source yields projected timing precisions below $30\,\unit{ps}$ over a distance of $5000\,\unit{km}$ (divided into $150\,\unit{km}$ sections) including conversion losses. With suitable adjustments or sufficiently frequent updates to account for Doppler shifts \cite{takenakaSatellitetogroundQuantumlimitedCommunication2017,wangSynchronizationUsingQuantum2021}, the same precisions and scaling behaviour should transfer readily to satellite-based links spanning intercontinental distances.

\section{Conclusion} \label{sec:Conclusion}
We have demonstrated the recovery of timing and frequency information from a sub-Poissonian quantum signal using the event-based \schemename scheme\hl{. }Our analysis focuses on applications beyond prepare-and-measure schemes, where the timing precision is the central quantity for interfacing remote quantum nodes. A timing precision of $22.0(5)\,\unit{ps}$ is experimentally achieved in the laboratory under a send-and-measure scenario using a telecom QD-based QLS, corresponding to a temporal self-overlap of $99.80(1)\%$. This provides a baseline for assessing the suitability of the scheme for more demanding quantum protocols.\\
By systematically characterizing the scheme performance across diverse experimental configurations, we identify applicability boundaries and demonstrate its robustness against channel loss and clock \hl{imperfections}. A field test over an intercity fiber link further confirms reliable operation under real-world conditions using low-cost, free-running oscillators.
The measured time deviations in the laboratory are comparable to recent implementations of the White Rabbit protocol \cite{gerritsWhiteRabbitassistedQuantum2022,mckenzieClockSynchronizationCharacterization2024,amies-kingUnrepeatedWhiteRabbit2025}, and superior to GNSS-based synchronization \cite{wangAnalysisGNSSCommon2025} or event-based synchronization with laser pulses \cite{spiessClockSynchronizationPulsed2023,wangSynchronizationUsingQuantum2021}. Simulations based on currently available sources indicate that timing precisions below $30\,\unit{ps}$ could be maintained across continental-scale networks composed of successive synchronization links.\\
In summary, this work establishes event-based synchronization with quantum light sources as a promising approach to reducing the hardware requirements and cost of quantum networks. \hl{Given suitable} quantum light sources, it offers a practical basis for \hl{efficiently} connecting remote quantum nodes and extending advanced quantum protocols towards global-scale networks.

\section*{ACKNOWLEDGEMENTS}
We thank Mattias Misera (PTB) for designing and building the crystal oscillator boards. We thank the companies Swabian Instruments, PriTel, EXFO, and Active Technologies for their continued and timely support. The authors gratefully acknowledge the funding by the German Federal Ministry of Research, Technology and Space (BMFTR) within the projects QR.N (16KIS2188, 16KIS2207), SQuaD (16KISQ117), SemIQON (13N16291) and QCyber (16KIS2590K), the European Research Council (MiNet GA101043851, ComPQT 101248542), the EMPIR programme co-financed by the participating states, the Deutsche Forschungsgemeinschaft (DFG, German Research Foundation) within the project InterSync (GZ: INST 187/880-1 AOBJ: 683478), and under Germany’s Excellence Strategy (EXC-2123) Quantum Frontiers (390837967). 

\section*{AUTHOR CONTRIBUTIONS}
F.D. conceived the idea for the project (CRediT: Conceptualization). J.H. constructed the experimental setups (CRediT: Conceptualization, Resources), designed and implemented the synchronization scheme (CRediT: Methodology, Software), conducted the presented measurements together with F.K. (CRediT: Investigation), and analyzed the resulting data (CRediT: Formal Analysis). Z.J. and J.Y., with support from R.J., constructed the extraction setup and performed the QD excitation (CRediT: Resources). J.W. assisted in the implementation of the synchronization scheme (CRediT: Methodology). E.P.R. provided support with instrumentation and optical experiments at LUH, and A.H., J.K., T.C.L. and S.K. provided facilities, assistance, and measurement devices at PTB, including the deployed fiber link (CRediT: Resources, Project Administration).  R.J., M.J., S.L.P., and P.M. designed and fabricated the QD source (CRediT: Resources). L.Y., H.L., and D.S. partially provided the SNSPD at LUH side, and provided accompanying technical support (CRediT: Resources). J.H. prepared the first manuscript draft and figures (CRediT: Visualization, Writing -- original draft) and revised it with the help of J.Y., J.K., T.C.L., M.Z., F.D. and all other co-authors (CRediT: Writing -- review \& editing). J.Y., M.Z., and F.D. supervised the project and acquired relevant funding (CRediT: Supervision, Funding Acquisition).

\section*{CONFLICT OF INTEREST}
The authors declare no conflicts of interest.

\section*{DATA AVAILABILITY}
The data that support the findings of this article are available from the authors upon reasonable request.

\bibliography{references}

\end{document}